# Relaxation of the electron excitation energy in a quantum well in a tilted quantizing magnetic field

M.P. Telenkov[1*], Yu.A. Mityagin[1], Rawan Aladawi[2]

[1]P.N. Lebedev Physical Institute of the Russian Academy of Sciences, 119991, Moscow, Russia.

[2]National University of Science and Technology «MISIS», Moscow 119 049, Russia

We modeled the intersubband relaxation of electronic excitation energy in a quantum well subjected to a quantizing magnetic field tilted with respect to the structure's layers. The effect of tilting the magnetic field on the relaxation has been established.

## 1. Introduction

A magnetic field alters the electron energy spectrum in a quantum well: the continuous two-dimensional subbands transform into discrete sets of Landau levels, each with a macroscopic degree of degeneracy [1]. This fundamental change in the energy-spectrum structure significantly modifies scattering and relaxation processes [2–25].

In a quantizing magnetic field, the Landau energy exceeds the level broadening, substantially suppressing single-electron interlevel elastic and quasi-elastic scattering processes (involving impurities, heterointerface roughness, acoustic phonons, etc.). Simultaneously, the high density of states at the Landau levels increases electron-electron scattering intensity. Consequently, electron-electron scattering becomes the dominant mechanism for redistributing electrons among the Landau levels, thereby defining the physical picture of the relaxation process [15, 20].

Electron relaxation processes in a quantum well have been studied in considerable detail when the magnetic field is directed perpendicular to the quantum well layers [6, 7, 11, 12, 15–20]. At the same time, tilting the magnetic field relative to the plane of the quantum-well layers can significantly—and even in qualitative manner—alter resonant tunneling and optical transitions between Landau levels [26–29]. More recently, we have developed a theory [21–25] of scattering between Landau levels in a quantum well subjected to a tilted magnetic field—that is, a configuration in which, in addition to a quantizing magnetic field directed perpendicular to the quantum well layers, a magnetic field component is applied along the layers. It was demonstrated [21-25] that this in-plane magnetic field component significantly modifies scattering rates, increasing the rates of certain transitions while decreasing those of others.

In this work, we model intersubband relaxation of electron excitation energy in a quantum well subjected to a quantizing tilted magnetic field, The model is based on the rate equations for Landau level populations employing the rate scattering matrix calculated according to the theory [21-25]. Analysing the temporal evolution of the Landau level populations, we establish the patterns governing the magnetic field tilt influence on the relaxation.

## 2. Relaxation processes in a tilted magnetic field

In this work, we study the temporal evolution of the relaxation kinetics of electron excitation energy in a quantizing magnetic field $\mathbf{B} = B_{\parallel}\mathbf{e}_y + B_{\perp}\mathbf{e}_z$ tilted relative to the z-axis (the growth direction of the structure perpendicular to the layers). We illustrate the effect of the magnetic field component $B_{\parallel}$ — parallel to the quantum well layers — on relaxation processes, using as the example a 25 nm-wide $GaAs/Al_{0.3}Ga_{0.7}As$ quantum well with an electron density of $N_{tot} = 1.5 \cdot 10^{10}$ $cm^{-2}$, subjected to the magnetic field component perpendicular to the layers $B_{\perp} = 3.5$ T. The crystal lattice temperature is $T_L = 4.2$ K.

At this value of $B_{\perp}$ and $B_{\parallel} = 0$, the structure features six Landau levels from the first subband (n=0–5) and three Landau levels from the second subband (n=0–2) that lie below the optical phonon energy. Since the Landau level energy ($\hbar\omega_c \approx 6$ meV) is an order of magnitude greater than the thermal energy ($k_B T_L \approx 0.4$ meV), and the degeneracy of each Landau level $\alpha \approx 1.7 \cdot 10^{11}$ $cm^{-2}$ significantly exceeds the electron density in the quantum well, only the lowest Landau level (1,0) is occupied when the electrons are in thermodynamic equilibrium with the crystal lattice. A non-equilibrium population is generated by selectively exciting electrons to the Landau level (2,0); thus, at the initial instant $t=0$, only levels (1,0) and (2,0) are populated, with densities of $N_{(1,0)} = 10^{10}$ $cm^{-2}$ and $N_{(2,0)} = 5 \cdot 10^{9}$ $cm^{-2}$, respectively.

The time dependence of the populations of Landau levels is calculated by solving the system of rate equations

$$\frac{dN_i}{dt} = J_i^{(+)} - J_i^{(-)}, \tag{1}$$

expressing the balance between electron fluxes within the system of Landau levels. In equation (1), $N_i$ is the population of the *i*-th Landau level (the two-dimensional electron density at that level), $J_i^{(+)}$ is the total flux of electrons arriving at the *i*-th Landau level (the average number of electrons arriving at the level per unit time, normalized to the sample area $L^2$ ), and $J_i^{(-)}$ is the total flux of electrons leaving the *i*-th Landau level.

In [15], the mechanism for relaxing energy of electrons excited to Landau levels below the optical phonon energy was established. It was shown that electron-electron scattering redistributes electrons among Landau levels, driving an upward flow of electrons along the ladder of Landau levels. When electrons reach Landau levels with energies close to or exceeding the optical phonon energy, they emit optical phonons. Consequently, the balance equations (1) account for the fluxes between Landau levels arising from both electron-electron scattering and scattering accompanied by the emission of optical phonon~~s~~.

In the case under consideration, where the population of Landau levels is significantly lower than their degeneracy, the flux of electrons leaving a Landau level and the flux of electrons arriving at that level—both resulting from electron-electron scattering—are given, in the first non-vanishing order of the RPA formalism, by the expressions [3]

$$J_{e-e,i}^{(-)} = \sum_{j,f,g} J_{e-e} \begin{pmatrix} i & j \\ f & g \end{pmatrix}, \tag{2}$$

and

$$J_{e-e,i}^{(+)} = \sum_{j,f,g} J_{e-e} \begin{pmatrix} f & g \\ i & j \end{pmatrix}, \tag{3}$$

where

$$J_{e-e}\begin{pmatrix} i & j \\ f & g \end{pmatrix} = W_{e-e}\begin{pmatrix} i & j \\ f & g \end{pmatrix} \cdot N_i N_j \left[1 - \frac{N_g}{\alpha}\right]\left[1 - \frac{N_f}{\alpha}\right] \tag{3}$$

is a total intensity of electron-electron scattering from Landau levels $i$ and $j$ to Landau levels $f$ and $g$ respectively (hereinafter, such a transition will be denoted as $\{i \to f; j \to g\}$,

$$W\begin{pmatrix} i & j \\ f & g \end{pmatrix} = \frac{2}{\alpha^2 L^2} \sum_{\substack{k_i, k_j \\ k_g, k_f}} \frac{4\pi}{\hbar} \left| V_{(f,i)(g,j)}(k_f, k_i, k_g, k_j) \right|^2 F^{e-e}_{(f,i)(g,j)}(k_f, k_i, k_g, k_j) \tag{4}$$

is an element of the electron-electron scattering rate matrix that corresponds to this transition,

$$\begin{aligned} &V^{e-e}_{(f,i)(g,j)}\left(k_f, k_i, k_g, k_j\right) = \int d\mathbf{r}_1 d\mathbf{r}_2 \psi^*_{f,k_f}(\mathbf{r}_1) \psi^*_{g,k_g}(\mathbf{r}_2) \times \\ &\times \frac{e^2}{\varepsilon \left| \mathbf{r}_1 - \mathbf{r}_2 \right|} \psi_{i,k_i}(\mathbf{r}_1) \psi_{j,k_j}(\mathbf{r}_2) \end{aligned}, \tag{5}$$

$\varepsilon_s$ - static dielectric permittivity.

In the Fermi's rule approximation [30], at $N \ll \alpha$, the flux of electrons leaving the Landau level $i$ and the flux of electrons arriving to the Landau level $i$, resulting from phonon emission, are given by the expressions [4]

$$J^{(-)}_{LO,i} = \sum_f J_{LO}\begin{pmatrix} i \\ f \end{pmatrix}, \tag{6}$$

and

$$J^{(+)}_{LO,i} = \sum_f J_{LO}\begin{pmatrix} f \\ i \end{pmatrix}, \tag{7}$$

where

$$J_{LO}\begin{pmatrix} i \\ f \end{pmatrix} = \frac{1}{\tau^{(L0)}_{i \to f}} \cdot N_i \left[1 - \frac{N_f}{\alpha}\right], \tag{8}$$

is a total electron-phonon scattering intensity from the Landau level $i$ to the Landau level $f$,

$$\frac{1}{\tau^{(LO)}_{i \to f}} = \frac{2}{\alpha L^2} \sum_{\substack{k_i, k_f \\ \mathbf{q}}} \frac{2\pi}{\hbar} \left| \left\langle \nu_f, n_f, k_f \left| \hat{H}_{e-ph}(\mathbf{q}) \right| \nu_i, n_i, k_i \right\rangle \right|^2 F^{(LO)}_{f,i}(k_f, k_i) \tag{9}$$

is a total electron-phonon scattering rate from the Landau level $i$ to the Landau level $f$,

$$\left\langle \nu_f, n_f, k_f \left| \hat{H}_{e-ph}(\mathbf{q}) \right| \nu_i, n_i, k_i \right\rangle = \int d\mathbf{r} \Psi^*_{(f,k_f)}(\mathbf{r}) \hat{H}_{e-ph}(\mathbf{q}) \Psi_{(i,k_i)}(\mathbf{r}), \tag{10}$$

$$\hat{H}_{e-ph}(\mathbf{q}) = i \left( 2\pi\hbar\omega_{LO} \frac{e^2}{\varepsilon_p L^3} \right)^{1/2} \frac{\exp(-i\mathbf{qr})}{q} \left[ 1 + N_B \left( \hbar\omega(\mathbf{q}) \right) \right]^{1/2}, \tag{11}$$

is the Fröhlich Hamiltonian for the interaction of electrons with longitudinal polar optical phonons (LO-phonons), $N_B(x) = \frac{1}{\exp(x/T_L) - 1}$ is the Planck distribution function, $\varepsilon_p^{-1} = \varepsilon_\infty^{-1} - \varepsilon_s^{-1}$, $\varepsilon_\infty$ is the high-frequency dielectric permittivity, and $\omega_{LO}$ is the LO-phonon frequency.

The form-factors

$$\begin{aligned} & F^{e-e}_{(f,i)(g,j)}(k_f, k_i, k_g, k_j) = \int dE_1 dE_2 dE_3 dE_4 \rho_{f,k_f}(E_1) \rho_{g,k_g}(E_2) \rho_{i,k_i}(E_3) \rho_{j,k_j}(E_4) \times \\ & \times \delta(E_1 + E_2 - E_3 - E_4) \end{aligned} \tag{12}$$

for electron-electron scattering and

$$F^{(LO)}_{f,i}(k_f, k_i) = \int dE_1 dE_2 \rho_{f,k_f}(E_1) \rho_{i,k_i}(E_2) \delta(E_2 - E_1 - \hbar\omega_{LO}) \tag{13}$$

for electron-optical phonon scattering express the energy conservation law during scattering, taking into account the finite width of the Landau levels. Based on [1,4,21,31-34], we approximate the single-particle density of states with a Gaussian

$$\rho_{i,k_i}(E) = \frac{1}{\sqrt{2\pi}\Gamma} \exp\left( -\frac{(E - E_i)^2}{2\Gamma^2} \right) \tag{14}$$

with a Landau-level width $\Gamma$ of 1 meV, which is typical for the type of structures and magnetic fields under consideration.

We calculate single-particle energy levels and wave functions within the effective-mass approximation of the envelope-function formalism [35]. In a quantum well subjected to a tilted magnetic field, there are three energy scales: the intersubband spacing $\Delta\varepsilon$, the Landau energy $\hbar\omega_c = eB_\perp / m_w c$, and a parameter $\hbar\omega_\parallel = eB_\parallel / m_w c$. We examine the case where the Landau energy $\hbar\omega_c$ is several times smaller than the intersubband spacing $\Delta\varepsilon$. In this scenario, for values $\hbar\omega_\parallel$ up to those approaching the intersubband spacing $\Delta\varepsilon$ (i.e., when the $tg\theta$ is less than or on the order of the $\Delta\varepsilon / \hbar\omega_c$), the following analytical expressions for the Landau levels and the wave functions of the stationary states remain valid [21, 23, 27, 28, 31, 35]

$$E_{(\nu,n)} = \varepsilon_\nu + \Delta_\nu\left(B_{\parallel}\right) + \hbar\omega_c\left(n + \frac{1}{2}\right) \tag{15}$$

and

$$\psi_{(\nu,n),k_x}(x, y, z) = \frac{\exp\left(ik_x x\right)}{\sqrt{L}} \varphi_\nu(z) \Phi_n\left(y - k_x \ell_c^2 - \langle z \rangle_\nu \frac{B_{\parallel}}{B_{\perp}}\right). \tag{16}$$

Here

$$\Delta_\nu\left(B_{\parallel}\right) = \frac{m_w \omega_{\parallel}^2}{2} \left(\delta z\right)_\nu^2 = \frac{e^2}{2 m_w c^2} \left(\delta z\right)_\nu^2 \cdot B_{\parallel}^2, \tag{17}$$

is a subband shift caused by the magnetic field component $B_{||}$,

$$\langle z \rangle_\nu = \int dz \overset{*}{\varphi}(z) z \varphi\left(z\right) \tag{18}$$

is the mean value of the electron's *z*-coordinate, and $\left(\delta z\right)_\nu$ is its standard deviation. Hereafter, we shall denote the *n*-th Landau level in the $\nu$-th subband as $\left(\nu, n\right)$.

The use of wave functions (16) significantly simplifies the expressions for scattering intensities, making them much more convenient for numerical calculations. Through partial analytical integration, it is possible to substantially reduce the dimensionality of the integrals and eliminate the Coulomb divergence in the integrand. The resulting expressions are presented in [21–23].

By solving the system of rate equations for given initial conditions, we determine the time dependence of the Landau-level populations, which in turn allows us to find the time dependence of the total energy of the electron subsystem. Although electron-electron scattering introduces strong nonlinearity—resulting in a highly non-exponential time dependence of the excitation energy [17]—we shall nonetheless use the time $\tau_{relax}$ required for the energy of the electron subsystem to decrease by a factor of *e* as an integral characteristic of the relaxation rate.

Figure 1 shows the dependence of the excitation-energy relaxation rate $1/\tau_{relax}$ on the magnetic-field component $B_{||}$ parallel to the structure layers. The relaxation rate increases rapidly with increasing $B_{||}$ and exhibits significant oscillations.

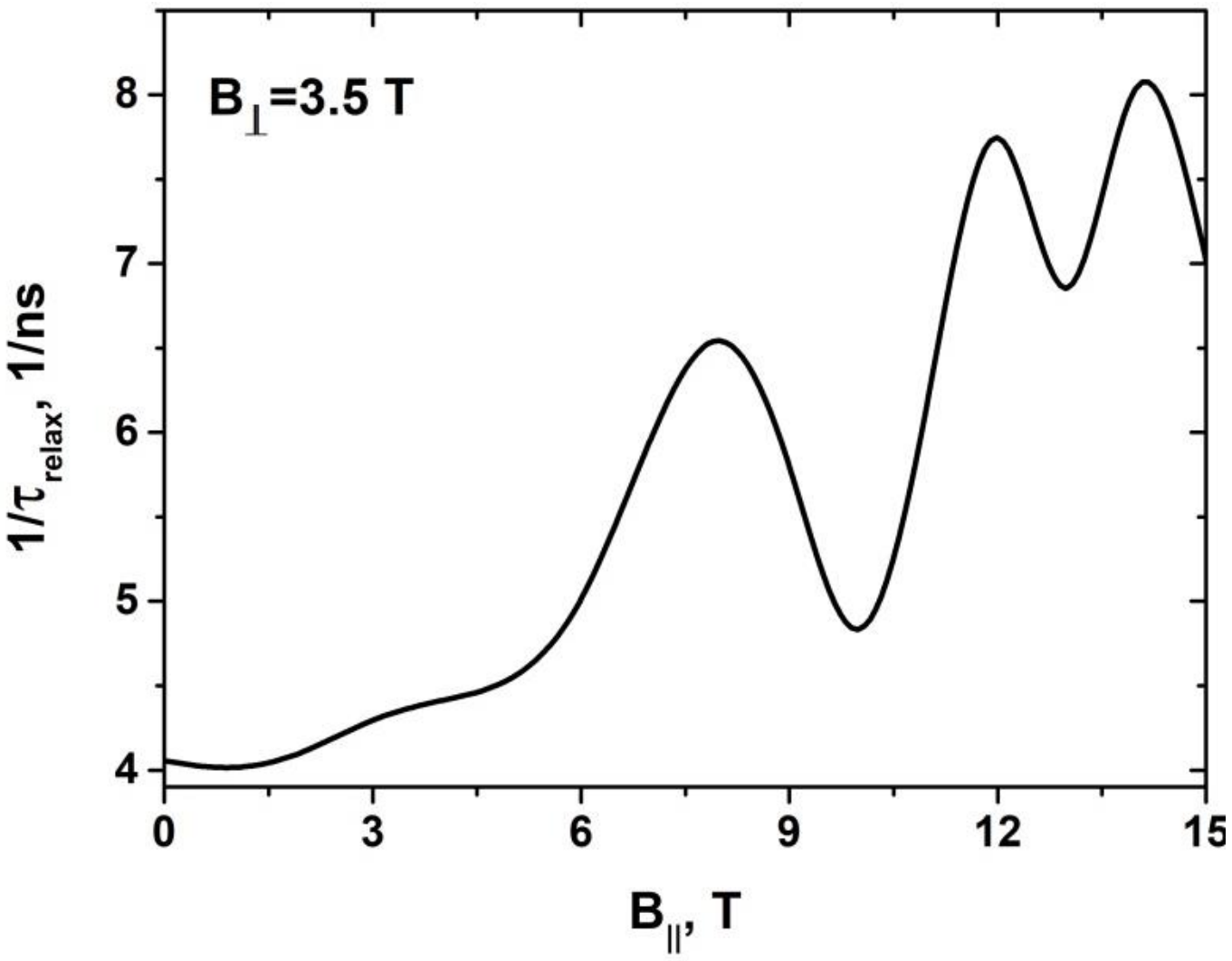

**Figure 1**. Dependence of the energy relaxation rate $1/\tau_{relax}$ of the electron subsystem on the magnetic field component $B_{||}$ parallel to the quantum well layers.

To understand the observed behavior, we first need to consider the mechanism of intersubband relaxation in a quantizing magnetic field perpendicular to the layers, as studied in [20]. It was shown there that intersubband energy relaxation occurs via two channels.

Initially, when only the (2,0) level in the upper subband is occupied, only intersubband transitions due to electron-electron scattering to the lower subband (indicated by the red arrows in Figs. 2a and 2b) are possible.

In channel I (shown schematically in Figure 2a), electrons that have entered the lower subband participate in intra-subband electron-electron scattering processes. Through these processes, some ascend the ladder of Landau levels within the lower subband (as indicated schematically by the blue arrows in Fig. 2a), reach the energy of an optical phonon, and emit phonons, transferring electronic excitation energy to the crystal lattice.

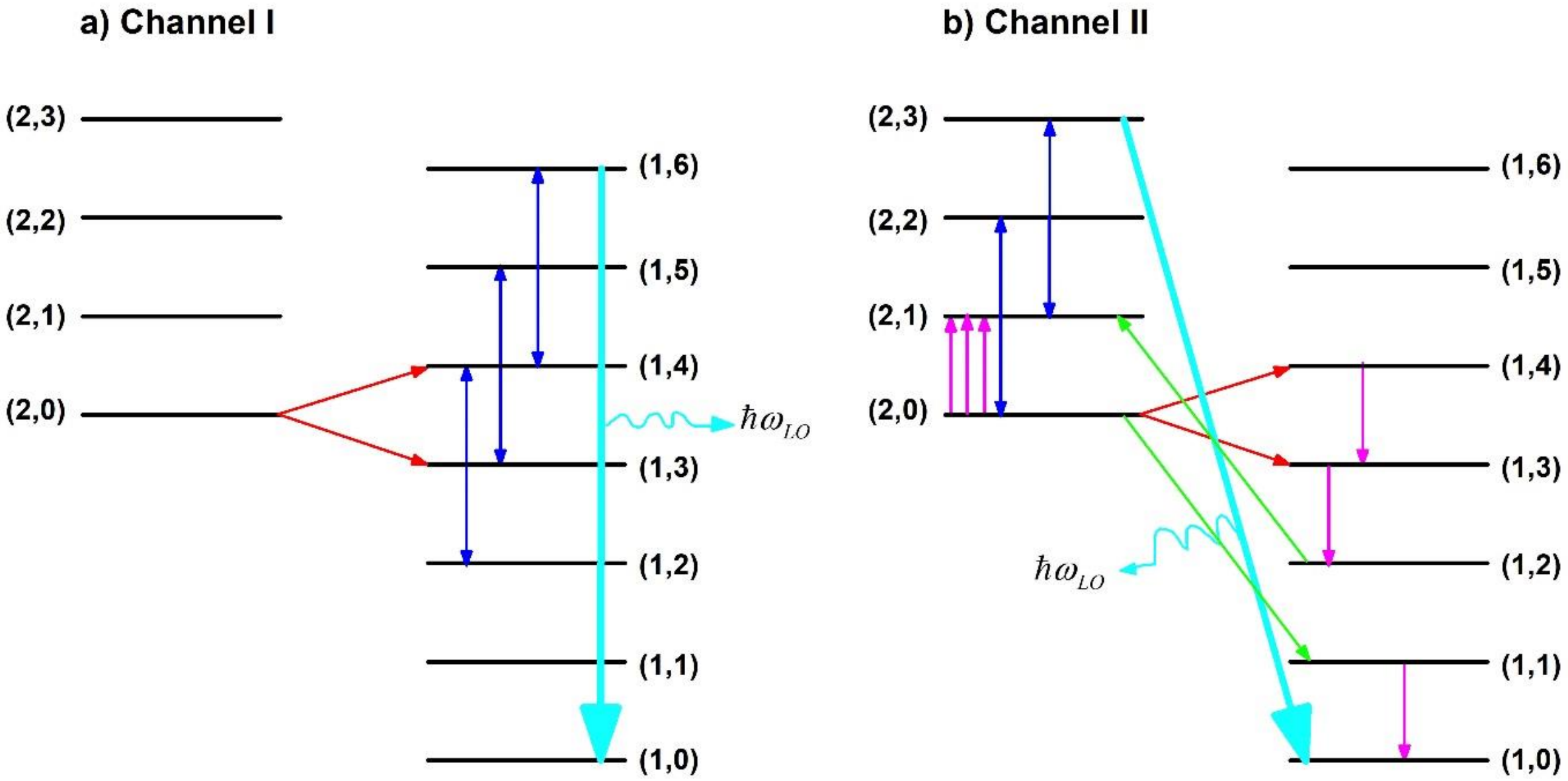

**Figure 2**. Schematic representation of a) channel I and b) channel II for the energy relaxation of intersubband excitation of electrons.

However, electrons that have reached excited Landau levels in the lower subband initiate electron-electron scattering processes in which the interacting electrons reside in different subbands; as a result of this scattering, each electron moves along the ladder of Landau levels within its respective original subband (type II intrasubband processes according to [20, 22]), indicated by the violet arrows in Fig. 2b). As shown in [20, 22], the rate of these transitions is comparable to the rate of type I intrasubband electron-electron scattering processes (involving electrons within the same subband) and, consequently, significantly exceeds the rate of intersubband scattering processes.

As a result, intra-subband electron-electron scattering processes of type II give rise to an additional relaxation channel—channel II, which is shown schematically in Figure 2b. Through the transitions induced by these scattering processes (e.g., {(2,0)→(2,1); (1,1)→(1,0)}, {(2,0)→(2,1); (1,2)→(1,1)}, {(2,0)→(2,1); (1,3)→(1,2)}, etc.), electrons from the excited level (2,0) populate level (2,1). This, in turn, enables the sequential population of higher Landau levels via intra-subband electron-electron scattering processes of type I within the upper subband (indicated by the blue arrows in Fig. 2b).

In other words, within channel II, type II intra-subband electron-electron scattering heats electrons in the upper subband. As a result, some of these electrons reach the optical-phonon energy and subsequently emit phonons while still in the upper subband. Reverse inter-subband transitions of type I, from the lower subband to the upper one, contribute negligibly to heating because the upper Landau levels in the lower subband are sparsely populated.

In principle, type II intersubband electron-electron scattering processes [22] are also possible, in which electrons within the same subband interact, causing one electron to transition to a different subband. In contrast, the second electron remains in the initial one. It was shown in [22] that such transitions between adjacent subbands are forbidden in symmetric structures.

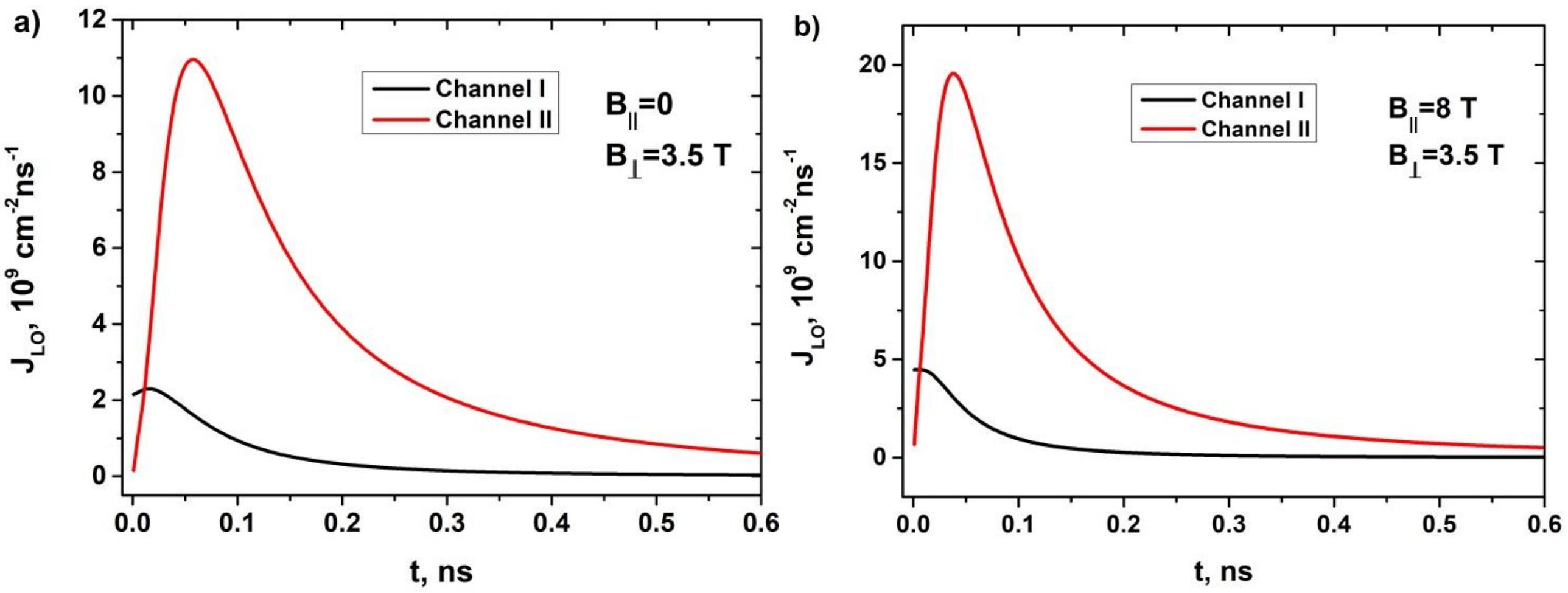

**Figure 3**. Dependence of the phonon emission intensity (the number of phonons emitted per unit time, normalized to the unit area of the structure) in channel I (black curve) and channel II (red curve) on time a) at $B_{||}$=0 and b). at $B_{||}$=8 T.

Intersubband electron-electron scattering processes of type III [22] (green arrows in Fig.2b) also contribute to the heating of electrons in the upper subband; in these processes, the interacting electrons initially reside in different subbands, and the scattering event causes one electron to transition from the first subband to the second. In contrast, the other electron moves from the second subband to the first one (indicated by green arrows in diagram 2b). Specifically, such transitions—for example, {(2,0)→(1,0); (1,1)→(2,0)} or {(2,0) → (1,1); (1,2→ (2,1)}—transfer electrons from the excited level (2,0) to the level (2,1). Moreover, the rate of these transitions significantly exceeds the rate of type I intersubband electron-electron scattering processes.

As shown in [20], over time, the phonon emission intensity in channel II becomes dominant over that in channel I (see Figure 3), so channel II essentially determines the observed relaxation pattern. For instance, in the structure under consideration, more than 80 percent of the electron excitation energy relaxes via channel II.

Let us now discuss how the intersubband relaxation described above is changed when a magnetic field $B_{||}$ parallel to the layers is applied. First, an analysis of the time dependence of Landau-level populations and the electron fluxes between the levels shows that the intersubband relaxation mechanism persists even in a tilted magnetic field. However, the component $B_{||}$ of the magnetic field significantly alters the rates of the scattering processes that govern the kinetics.

The primary effect of the magnetic field component $B_{||}$ on scattering processes can be divided into two aspects [21–25].

First, the magnetic field component parallel to the layers, $B_{||}$, leads to a mixing of the dimensional and magnetic quantizations [36]. In cases where the subband energy exceeds the Landau energy, this manifests as a shift in the center of the linear harmonic oscillator by an amount $\langle z \rangle_{\nu} B_{||} / B_{\perp}$ (see expression (16)). Consequently, the matrix elements of the scattering Hamiltonians—and, by extension, the scattering rate amplitudes—become functions not only of the quantizing component $B_{\perp}$ of the magnetic field, but also of the magnetic field component $B_{||}$ parallel to the quantum well layers.

The second aspect of the effect is that the component $B_{||}$ causes each subband to shift as a whole by the amount (17) that is proportional to $B_{||}^2$.

The first effect vanishes for transitions in which the mean coordinates of electrons $\langle z \rangle_{\nu}$ along the growth axis are identical in the initial and final states. In this case, $B_{||}$ shifts the initial- and final-state wave functions within the layer planes by the same amount. Consequently, the matrix elements of the Hamiltonians that describe scattering become independent of $B_{||}$.

This condition necessarily holds for all intra-subband transitions—both intrasubband electron-electron scattering of type I and type II—,where each electron moves along the ladder of Landau levels within its initial subband, and optical phonon scattering between Landau levels within the same subband. Since $B_{||}$ shifts each subband as a whole, the resonance condition for all intra-subband transitions also remains unchanged. Thus, the parallel component $B_{||}$ of the magnetic field has no effect on the rates of intra-subband transitions and, by extension, on intra-subband relaxation processes.

The influence of $B_{||}$ on the intersubband transition rates depends significantly on the symmetry of the structure's potential profile $U(z)$. In the case of a symmetric quantum well, the mean coordinates $\langle z \rangle_{\nu}$ for all subbands are identical due to a specific parity of $\varphi(z)$. Consequently, the change in the wave functions (16) caused by $B_{||}$ has virtually no effect on the rates of any transitions, including intersubband transitions.

Thus, in symmetric quantum wells, the primary effect of $B_{||}$ stems from a shift in each subband by an amount (17) which is proportional to $B_{||}^2$ and the root-mean-square fluctuation $\delta z_{\nu} = \sqrt{\langle z^2 \rangle_{\nu} - \langle z \rangle_{\nu}^2}$. Since $\delta z_{\nu}$ increases as the subband index $\nu$ grows, the application of $B_{||}$ results in an increase in the spacing between subbands that is proportional to $B_{||}^2$:

$$\delta\varepsilon_{if} = \Delta_{\nu_i}\left(B_{||}\right) - \Delta_{\nu_f}\left(B_{||}\right) = \frac{e^2}{2m_w c^2}\left[\left(\delta z\right)_{\nu_i}^2 - \left(\delta z\right)_{\nu_f}^2\right] \cdot B_{||}^2 \tag{19}$$

Since $\delta z_{\nu}$ increases with the width $a$ of the quantum well (for deep levels, $\delta z_{\nu}$ is approximately proportional to $a^2$), this increase—and, consequently, the effect of $B_{||}$ on scattering—becomes significantly more pronounced in wider quantum wells.

The increase in the separation between subbands, brought about by $B_{||}$, means that the energy conservation laws for intersubband transitions are satisfied at different values of the quantizing component $B_{\perp}$ of the magnetic field (i.e., it leads to a shift of the intersubband transition resonances toward different values of $B_{\perp}$).

In this work, we focus on the second mechanism of the $B_{||}$ effect—specifically, how this resonance shift affects intersubband relaxation processes. For this reason, we consider a symmetric quantum well.

In [22] and [23], the resonance condition in a tilted magnetic field was analyzed for various transition types involving electron-electron scattering and optical-phonon emission, respectively. It was shown that the $B_{||}$ component does not affect the resonance condition for type III intersubband electron-electron scattering processes and, consequently, has no impact on the rate of this type of scattering in symmetric wells. For intersubband scattering processes characterized by a resonant dependence of the scattering rate on $B_{\perp}$—namely, intersubband scattering with optical-phonon emission and type I and II intersubband scattering processes—the $B_{||}$ component causes the resonance to shift to another value of the quantizing magnetic-field component $B_{\perp}$.

$$B_{\perp} = B_{\perp}^{(0)} + \delta B_{\perp} \tag{20}$$

The relative magnitude of this shift is

$$\frac{\delta B_{\perp}}{B_{\perp}^{(0)}} = \frac{\delta\varepsilon_{if}\left(B_{||}\right)}{\Delta\varepsilon_{if}} \frac{1}{1 - \frac{\hbar\omega_{LO}}{\Delta\varepsilon_{if}}}. \tag{21}$$

for intersubband scattering processes with emission of optical phonons [23], and

$$\frac{\delta B_{\perp}}{B_{\perp}^{(0)}} = \frac{B_{\perp} - B_{\perp}^{(0)}}{B_{\perp}^{(0)}} = \frac{\delta\varepsilon_{if}\left(B_{||}\right)}{\Delta\varepsilon_{if}} \tag{22}$$

for intersubband electron-electron scattering processes of type I [22], where $\Delta\varepsilon_{if}$ is the distance between the subbands at $B_{||} = 0$.

In this work, we consider a situation where two subbands lie below the optical phonon energy. Consequently, for the transitions of interest—from the first to the second subband — $\hbar\omega_{LO} / \Delta\varepsilon_{if} > 1$, and the electron-phonon scattering resonances shift toward lower magnetic field values (Fig. 4). At the same time, the electron-electron scattering resonances shift in the opposite direction—toward higher magnetic field values and by a different magnitude (Fig. 5). Therefore, the application of an additional magnetic field component $B_{||}$ does not lead to a simple shift of the relaxation pattern toward other values of $B_{\perp}$, but results in a more complex behavior of the relaxation time, as shown in Fig. 1.

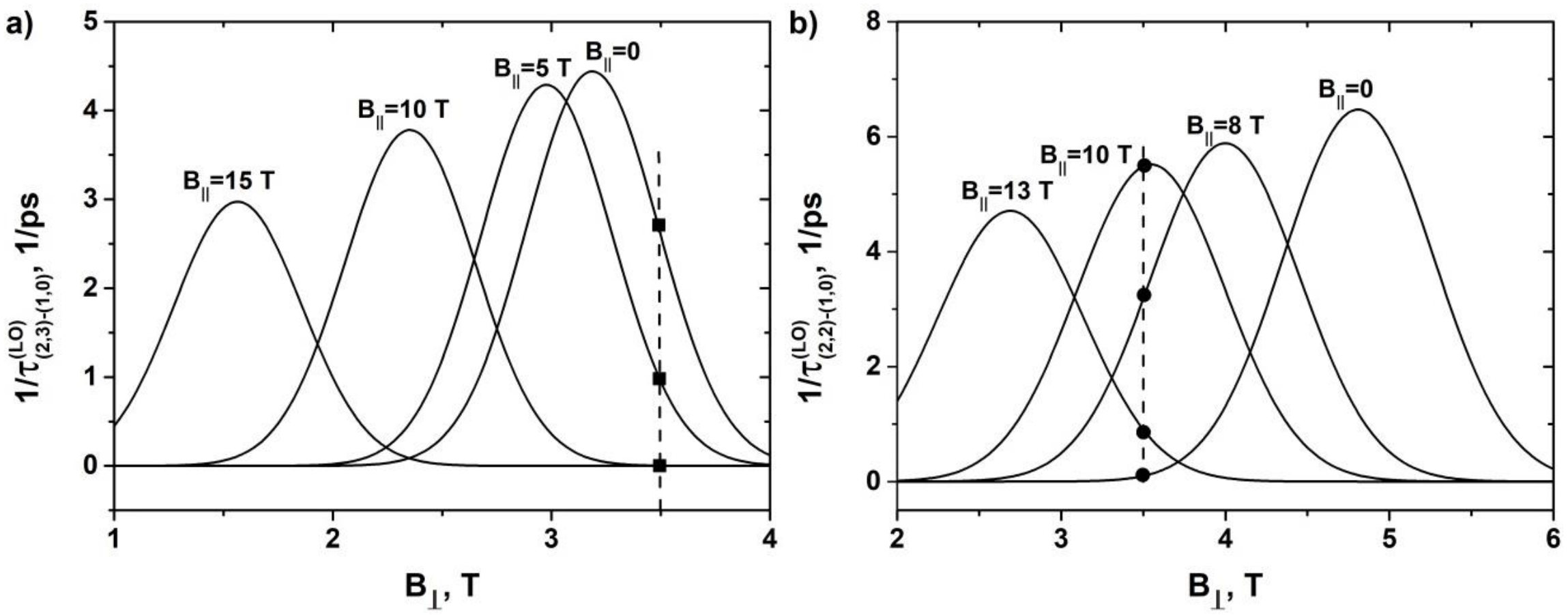

**Figure 4**. Dependence of the scattering rate involving the emission of optical phonons on the quantizing component $B_{\perp}$ of the magnetic field for various values of the magnetic field component $B_{||}$ parallel to the quantum well layers. a) Transition $(2,3) \rightarrow (1,0)$. b) Transition $(2,2) \rightarrow (1,0)$.

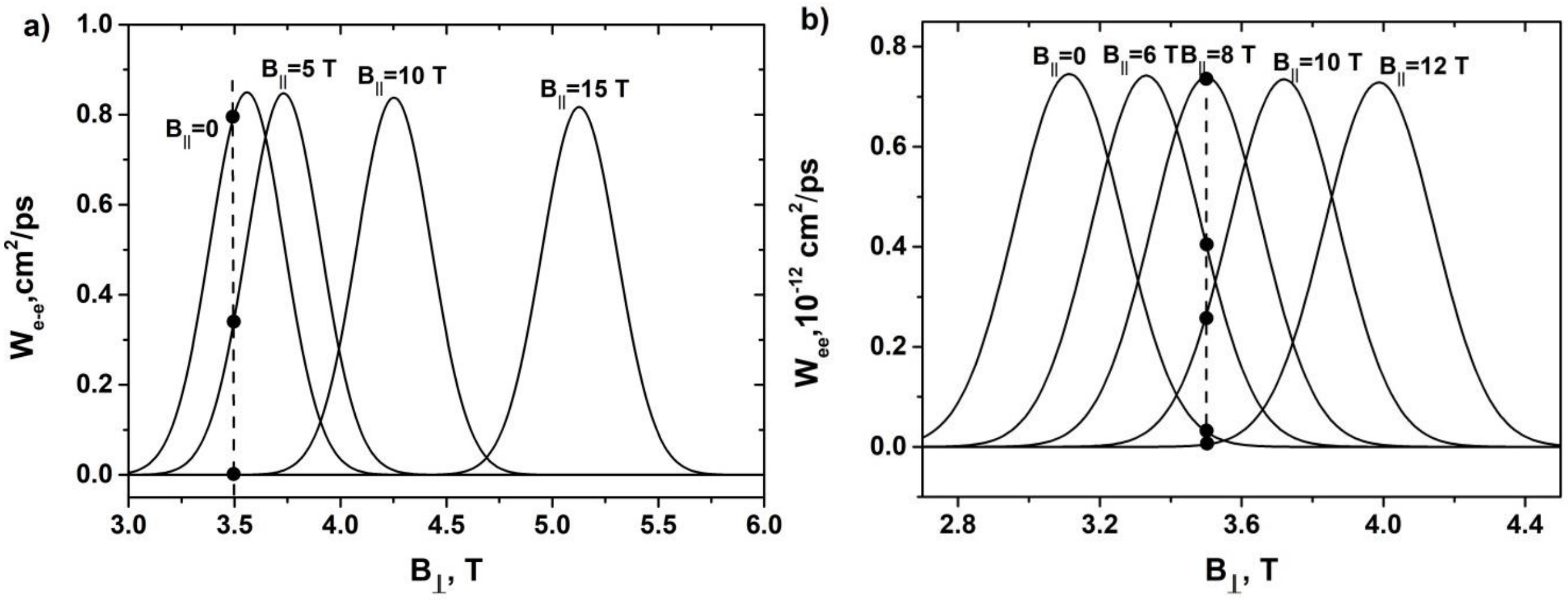

**Figure 5**. Dependence of the type I intersubband electron-electron scattering rate on the quantizing component of the magnetic field $B_{\perp}$ for various values of the magnetic field component $B_{||}$ parallel to the quantum well layers. a) Transition $\{(2,0) \rightarrow (1,3); (2,0) \rightarrow (1,4)\}$. b) Transition $\{(2,0) \rightarrow (1,4); (2,0) \rightarrow (1,4)\}$.

Since the shift in intersubband transition resonances increases significantly with quantum-well width, it reaches substantial values in the wide quantum wells investigated in this work—wells that contain two subbands below the optical phonon energy. This leads to a significant change in the rates of scattering processes at moderate values of $B_{||}$ (Figs. 6 and 7). Consequently, this pronounced alteration in scattering rates strongly effects relaxation processes (Fig. 1).

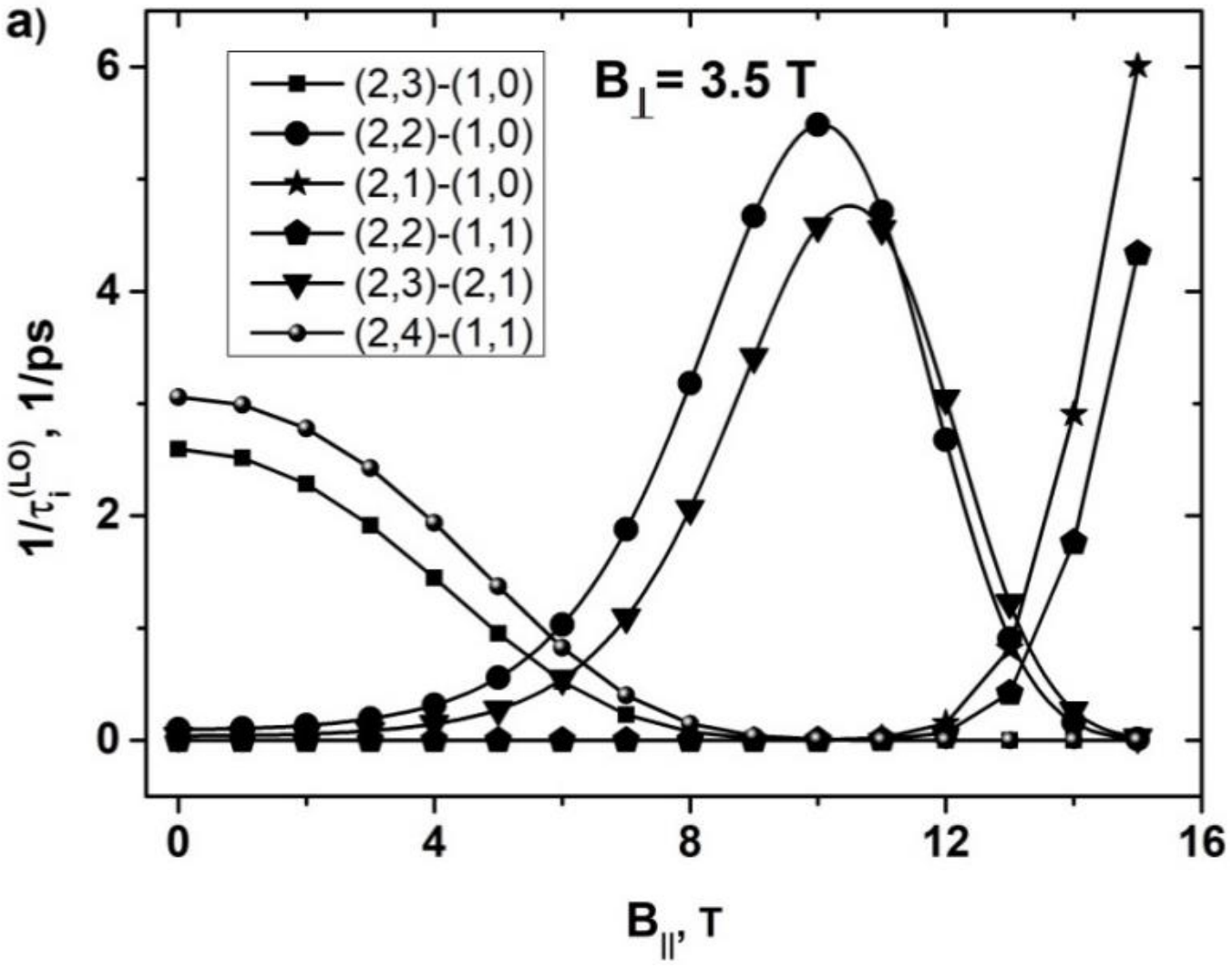

**Figure 6**. Dependence of the optical phonon emission scattering rate on the component of the magnetic field $B_{||}$ parallel to the quantum-well layers, for a fixed value of the quantizing component of the magnetic field $B_{\perp}$=3.5 T.

Two mechanisms for this influence can be identified.

The first mechanism stems from the fact that an increase in the subband separation—caused by $B_{||}$ brings the lower-lying levels of the second subband into resonance with the scattering of an electron by optical phonons (as it transitions from the second subband to the first one). Consequently, the distance an electron must traverse—moving up the ladder of Landau levels within the second subband—to reach the optical-phonon energy threshold is reduced. This leads to an increase in the relaxation rate.

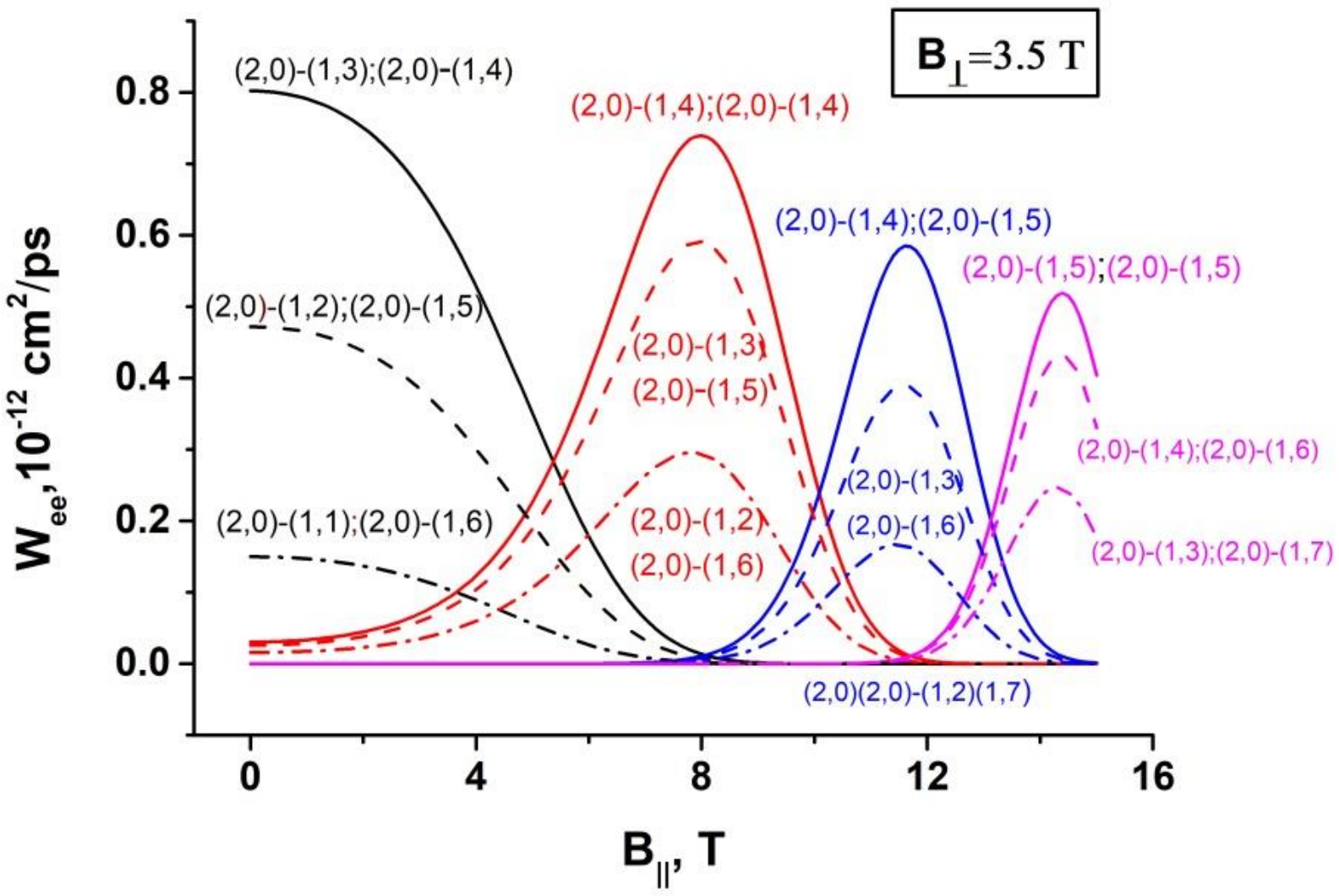

**Figure 7**. Dependence of the electron-electron scattering rate for various transitions on the component of the magnetic field $B_{||}$ parallel to the quantum-well layers, for a fixed value of the quantizing component of the magnetic field $B_{\perp}$=3.5 T.

A second mechanism of $B_{||}$ influencing inter-subband relaxation arises because an increase in the separation between subbands at a fixed value of the quantizing magnetic field component $B_{\perp}$—and the consequent shift of the Landau levels in the upper subband relative to those in the lower subband—disrupts the resonance condition for type I intersubband electron-electron scattering transitions, while simultaneously bringing other transitions of this type into resonance (as shown in Fig. 7). Resonance for type I inter-subband electron-electron scattering occurs not only when the Landau levels of the two subbands coincide, but also when the Landau levels of the upper subband lie exactly halfway between the Landau levels of the lower subband. Consequently, the electron flux from the (2,0) level into the lower subband exhibits an oscillatory dependence on the magnetic field component $B_{||}$ (the red curve in Fig. 8), with a period approximately equal to the subband shift of $\hbar\omega_c / 2$. Since this specific flux triggers and drives the relaxation process in both channels, its oscillations are superimposed onto the overall increase in the relaxation rate—an effect that becomes apparent when the subband shift exceeds the width of the Landau level. This is clearly illustrated in Fig. 8, which compares the electron flux from the (2,0) level (at the initial instant $t=0$) with the relaxation rate as a function of the magnetic field component $B_{||}$.

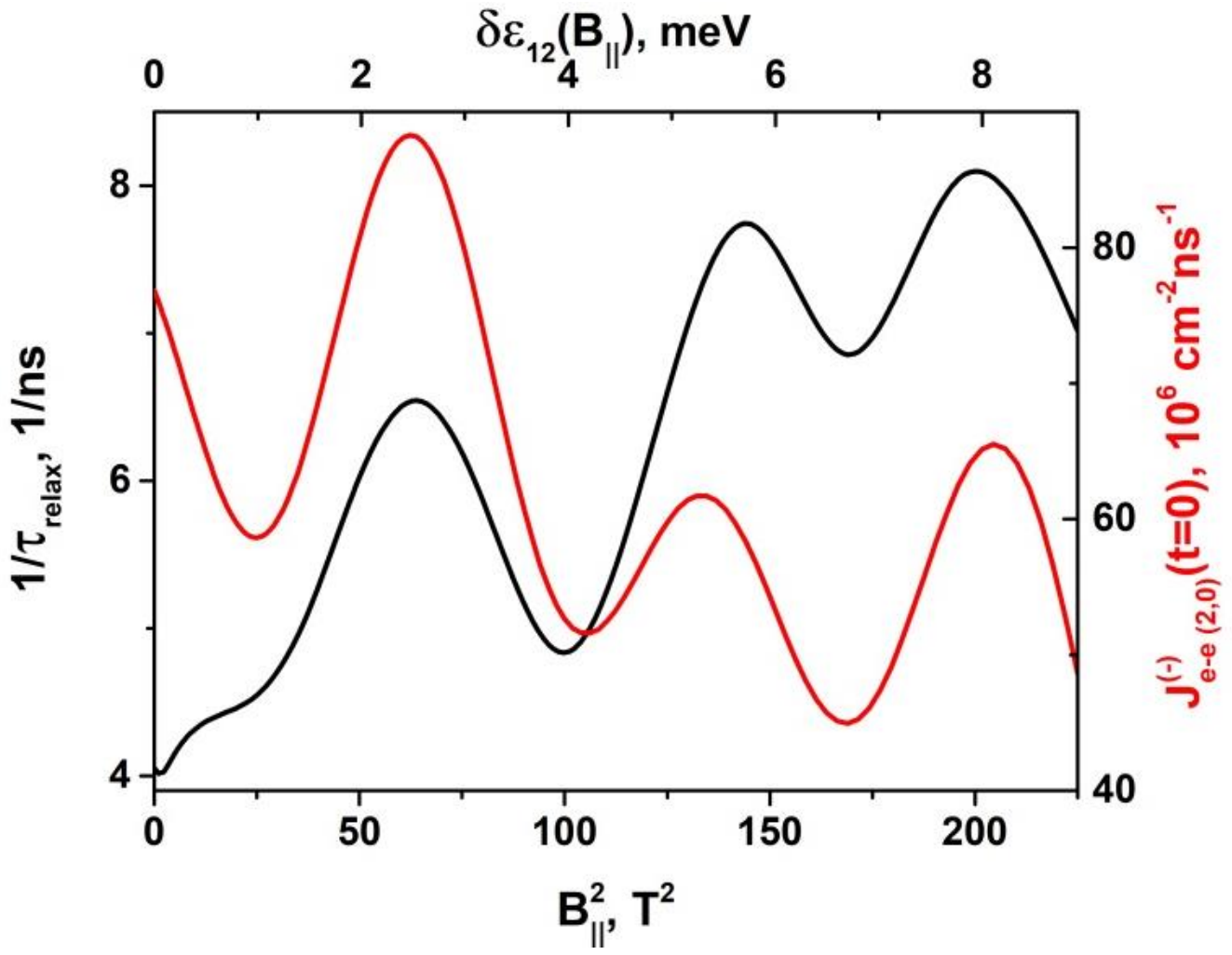

**Figure 8**. Dependence of the relaxation rate (black curve) and the electron flux from the Landau level (2,0) at the initial instant $t=0$ (red curve corresponds to right ordinate axis) on the component of the magnetic field $B_{||}$ parallel to the quantum well layers. $B_{\perp}$=3.5 T. The upper abscissa axis shows the subband shift induced by $B_{||}$.

In a magnetic field tilted with respect to the quantum-well layers, the contribution to relaxation from intersubband electron-electron scattering processes of type III (Fig. 9) is significantly enhanced. This is because, as the $B_{||}$ increases, the energy levels of the second subband—into which these processes scatter electrons from the lower subband—approach the optical-phonon energy level.

For a chosen value of the magnetic field applied transverse to the layers, $B_{\perp}$ = 3.5 T, the Landau level (2, 0) in the quantum well under consideration is situated midway between Landau levels (1, 3) and (1, 4) of the first subband; this significantly suppresses single-electron intersubband quasi-elastic scattering processes involving acoustic phonons. The $B_{||}$-induced subband shift causes the Landau levels of the second and first subbands to coincide, which, in turn, substantially enhances acoustic-phonon intersubband electron scattering processes. Therefore, it is necessary to incorporate acoustic-phonon scattering into the system of rate equations (1) by adding the corresponding transition rates between Landau levels, calculated using Fermi's golden rule for the case of $N << \alpha$ [5, 6].

$$j_{i \to f}^{(LA)} = \frac{1}{\tau_{i \to f}^{(LA)}} \cdot N_i \left[ 1 - \frac{N_f}{\alpha} \right], \tag{23}$$

where

$$\begin{aligned} \frac{1}{\tau_{i \to f}^{(LA)}} = \frac{2}{\alpha L^2} \sum_{k_i, k_f, \mathbf{q}} \frac{2\pi}{\hbar} \left[ N_B \left( \frac{\hbar\omega(q)}{T_L} \right) + 1 \right] \times \\ \times \left| \left\langle \nu_f, n_f, k_f \left| \widehat{H}_{e-LA} \right| \nu_i, n_i, k_i \right\rangle \right|^2 \cdot F_{f,i}^{(LA)}(k_f, k_i, \mathbf{q}) \end{aligned} \tag{24}$$

is total transition rate from a Landau level $i = (\nu_i, n_i)$ to a Landau level $f = (\nu_f, n_f)$

$$\widehat{H}_{e-LA} = i \sqrt{\frac{D^2}{2\rho c_s^2 L^3} \cdot \hbar\omega_{LA}(q)} \exp(-i\mathbf{qr}) \tag{25}$$

is Hamiltonian in the deformation potential approximation for the interaction of electrons with longitudinal acoustic phonons, $D$ is the deformation potential, $\rho$ is the density, $\omega_{LA}(\mathbf{q}) = c_s q$ is the phonon dispersion relation, and, $c_s$ is the speed of sound,

$$F_{f,i}^{(LA)}(k_f, k_i, \mathbf{q}) = \int dE_1 dE_2 \rho_{f,k_f}(E_1) \rho_{i,k_i}(E_2) \delta\left(E_2 - E_1 - \hbar\omega_{LA}(\mathbf{q})\right). \tag{26}$$

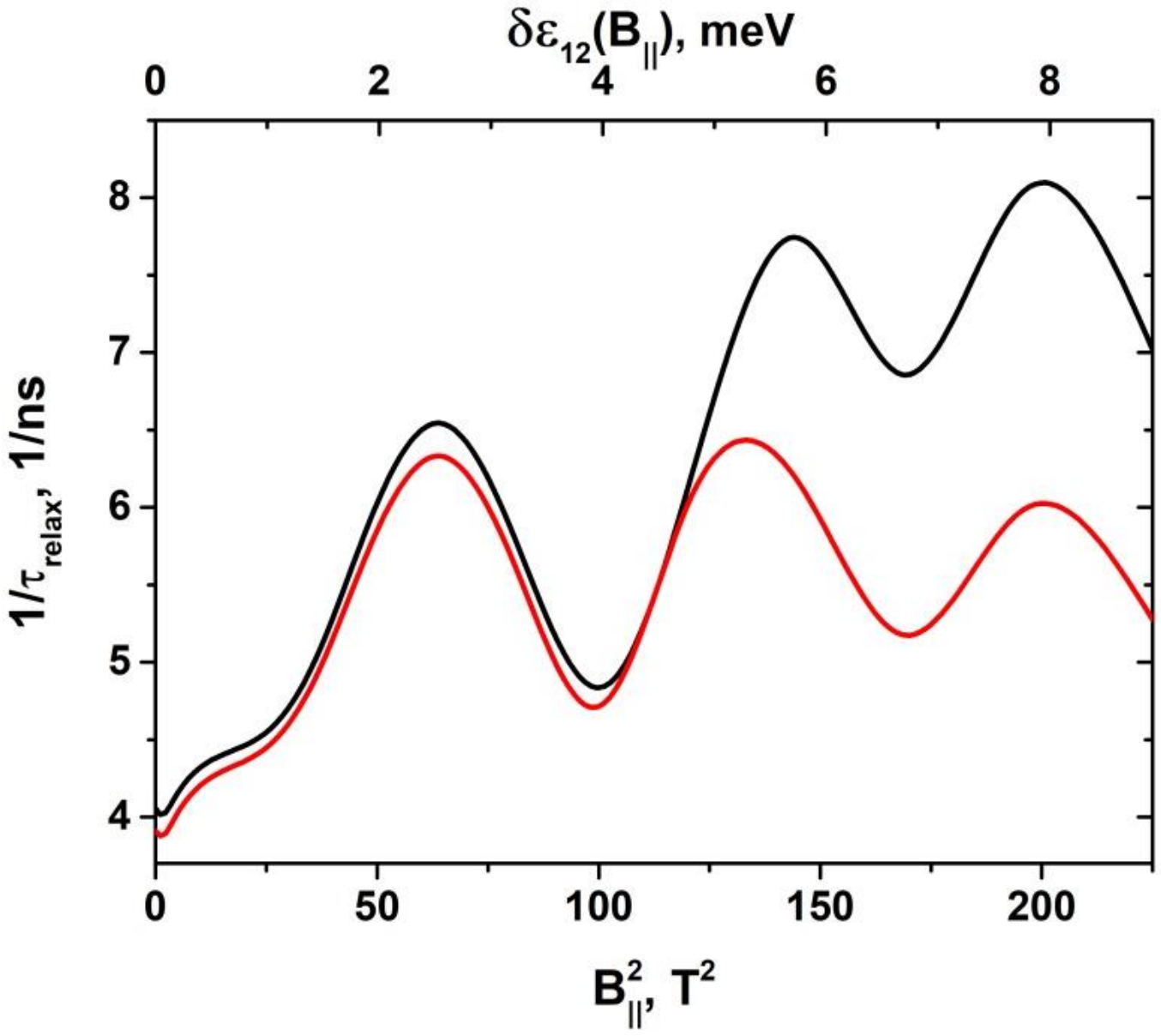

**Figure 9**. Dependence of the relaxation rate on $B_{||}$, calculated with (black curve) and without (red curve) taking into account intersubband electron-electron scattering processes of type III.

Note that using the wave functions in (16) significantly simplifies expression (24) by allowing partial analytical integration. The resulting expressions can be found in [24].

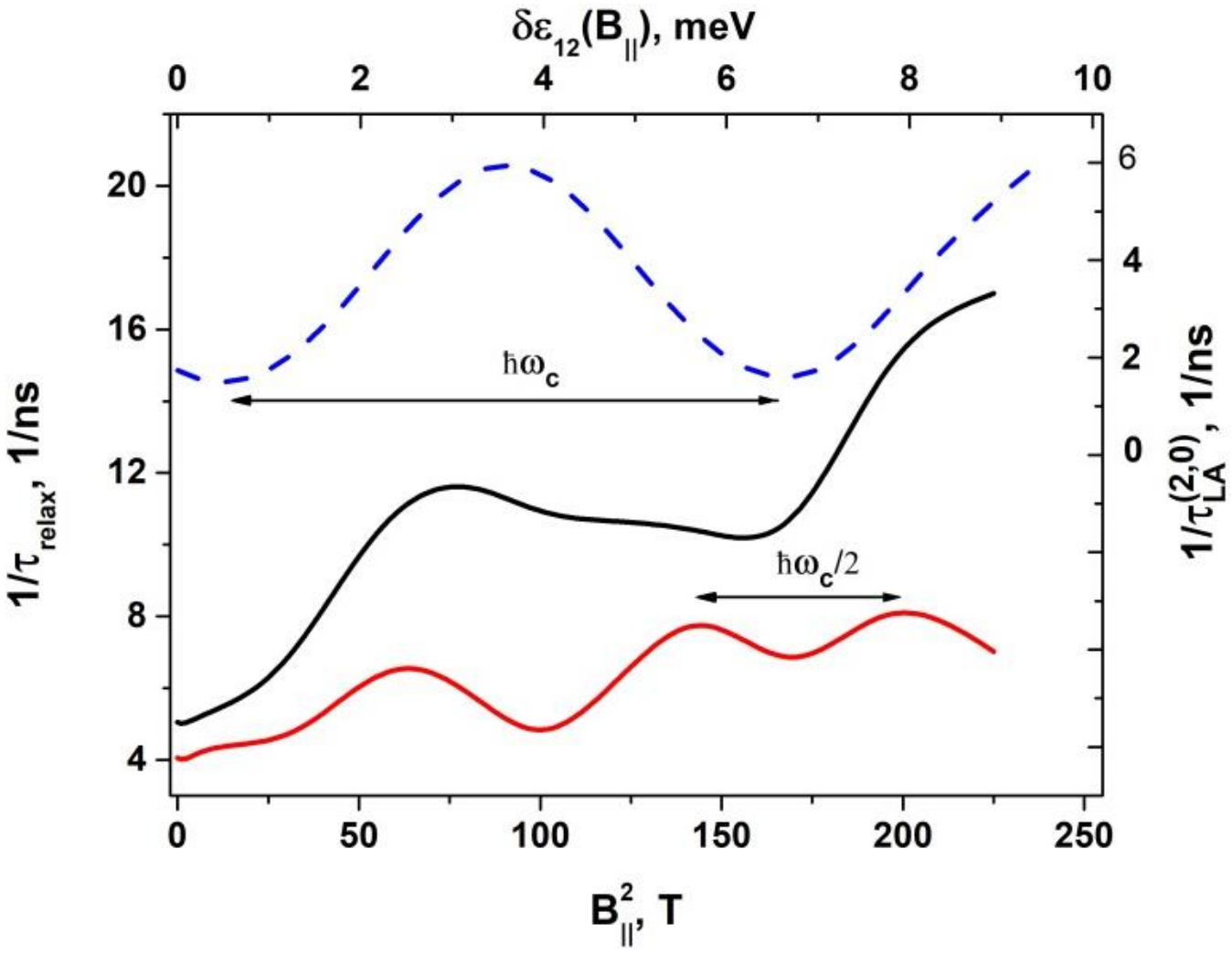

**Figure 10**. Dependence of the relaxation rate on $B_{||}$, calculated with (black curve) and without (red curve) accounting for scattering processes involving the emission of acoustic phonons. The blue line represents the total scattering rate via acoustic-phonon emission from level (2,0) (right ordinate axis).

Figure 10 shows the dependence of the relaxation rate $1/\tau_{relax}$ on $B_{||}$ calculated by accounting for scattering processes involving the emission of acoustic phonons. The curve undergoes a transformation. First, the overall relaxation rate increases because of an enhanced flux of electrons from the Landau level (2,0) during the initial stage, which activates both relaxation channels. Furthermore, oscillations in the relaxation rate arising from variations in the intersubband electron-electron scattering rate are superimposed on oscillations in the intersubband electron-acoustic phonon scattering rate.

As noted above, the total electron-electron scattering rate from the (2,0) level oscillates as $B_{||}$ varies, with a period approximately equal to the subband shift by an amount $\hbar\omega_c/2$. Resonance in intersubband scattering involving acoustic-phonon emission occurs only when the Landau levels of the upper and lower subbands are closely aligned, a consequence of the quasi-elastic nature of this process [24]. Consequently, the total acoustic-phonon scattering rate from the (2,0) level exhibits oscillations with a period corresponding to a subband shift of approximately $\hbar\omega_c$. As a result, the dependence of the scattering rate $1/\tau_{relax}$ on $B_{||}^2$ manifests as a superposition of two oscillatory components with periods that differ by a factor of approximately two.

## 3. Conclusion.

We have modeled the intersubband relaxation of electronic excitation energy in quantum wells subjected to a quantizing magnetic field tilted with respect to the heterostructure layers. We show that the component of the magnetic field parallel to the layers increases the energy relaxation rate. This increase is due to an enhancement of the relaxation channel involving the emission of optical phonons by electrons in the upper subband; this enhancement, in turn, is caused by the upper subband shifting closer to the optical phonon energy—a shift induced by the parallel magnetic field component $B_{||}$. We also observe an oscillatory component in the relaxation rate, which arises from the switching between different intersubband scattering channels—specifically, electron-electron scattering and scattering accompanied by the emission of acoustic phonons—as a result of the subband shifts induced by $B_{||}$.